\documentclass[preprint]{JASA}

\begin{document}

\title[Estimating detection spaces for passive acoustic monitoring]{Estimating detection spaces using reciprocity for passive acoustic monitoring of birds in mountainous terrains}

\author{Arthur Guibard}
\affiliation{Ecole Centrale de Lyon, Université Lyon 1, INSA Lyon, CNRS, LMFA UMR5509, Ecully,France}
\affiliation{ENES Bioacoustics Research Laboratory, University of Saint-Etienne, CRNL, CNRS, Inserm, Saint-Etienne, France}
\author{Sébastien Ollivier}
\email{sebastien.ollivier@univ-lyon1.fr}
\affiliation{Université Lyon 1, Ecole Centrale de Lyon, INSA Lyon, CNRS, LMFA UMR5509, Villeurbanne, France}
\author{Didier Dragna}
\affiliation{Ecole Centrale de Lyon, Université Lyon 1, INSA Lyon, CNRS, LMFA UMR5509, Ecully,France}
\author{Jérémy Rouch}
\affiliation{ENES Bioacoustics Research Laboratory, University of Saint-Etienne, CRNL, CNRS, Inserm, Saint-Etienne, France}
 
\author{Frédéric Sèbe}			
\affiliation{Office Français de la Biodiversité (OFB), Direction de la Recherche et de l’Appui Scientifique – Service Anthropisation et Fonctionnement des Ecosystèmes Terrestres, Gières, France}

\preprint{A. Guibard et~al.}	

\date{\today} 

\begin{abstract}
\nolinenumbers
This article addresses the issue of mapping the detection space of recording devices in natural environments in the context of passive acoustic monitoring of birds. 
The proposed method is based on the principle of reciprocity and on the numerical simulation of sound propagation.
To illustrate its implementation in a concrete scenario and show how to use the proposed approach, it is applied to the acoustic monitoring of a bird species (the Rock Ptarmigan) in the French Alps during the breeding season.
The results show that the proposed approach is effective for studying the variability in the detection space of autonomous recording units as a function of environmental parameters and background noise.
Knowing the extent of the detection space also permits to normalize the quantitative data computed from audio recordings and can lead to more consistent indices.
\end{abstract}

\maketitle

\nolinenumbers

\section{Introduction}\label{sec:intro_article3}

\begin{figure}
{\centering \includegraphics[width=\columnwidth]{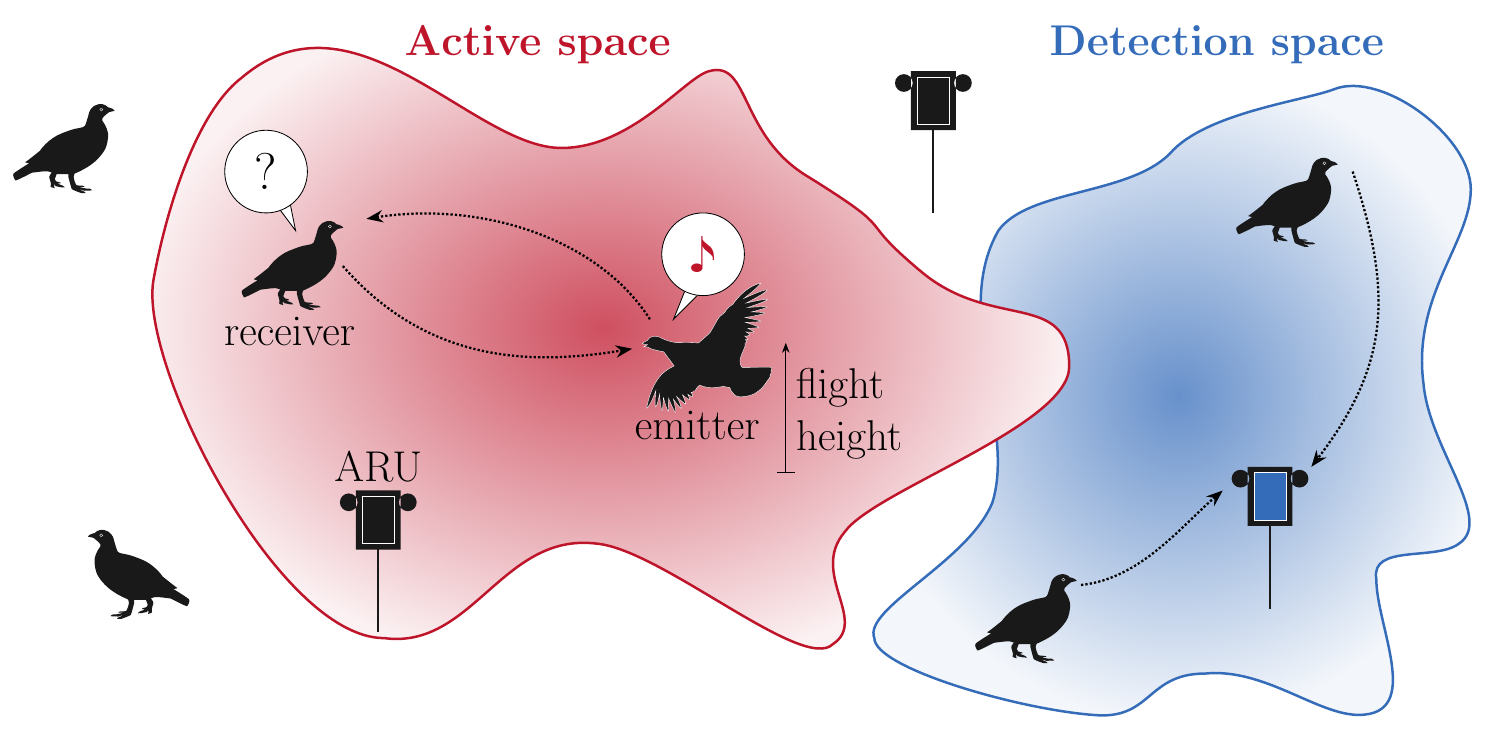}}
\caption{Sketch illustrating the active space of an emitter (here a bird) and the detection space of a receiver (here an ARU).}
\label{AS_DS.fig}
\end{figure}
The growing availability of autonomous recording units (ARU), combined with advances in audio analysis methods, makes ecoacoustics, through passive acoustic monitoring (PAM), an increasingly used approach to study ecosystems and species in their natural environment, while generally causing limited disturbance~\citep{darras_worldwide_2025,gibb_emerging_2019,sugai_pam_2019}.
Several studies already illustrate the diversity of ecological questions to which these devices can contribute. At the ecosystem scale, for example through the use of general acoustic indices~\citep{bradferlawrence_acoustic_2023,bradfer-lawrence_guidelines_2019}, ARUs allow for the assessment of forest restoration~\citep{ramesh_passive_2023,robinson_sound_2023} or the characterization of ecosystems~\citep{droge_listening_2021}. 
At the species scale, recent studies show that ARUs can notably document the responses of a target species to environmental disturbance~\citep{winiarski_passive_2026}, characterize habitat use~\citep{sherwood_passive_2026} or track variations in distribution~\citep{duarte_passive_2024,sherwood_passive_2026}.
However, the ecological interpretation of recordings depends not only on the sampling effort or on the performance of the algorithms; it also requires considering the detection capabilities of the audio devices and their variations according to environmental conditions~\citep{darras_detection_2016,darras_detection_2018,haupert_2023,suarezronay_accounting_2026}, which can be addressed through the notion of \textit{Detection Space} (DS), see Fig.~\ref{AS_DS.fig}. 
Without this step, observed differences in the recordings from one site to another or from one period to another might partly reflect variations in detectability rather than ecological changes.

The aims of this article are first to show that the DS of a recorder, or of a human or animal listener, can be estimated from a numerical model of acoustic propagation by applying the principle of reciprocity, and then to illustrate how this approach can help account for variations in detectability when interpreting passive acoustic monitoring data in complex environments.
The DS is defined as the space in which acoustic sources can be detected, that is where the \textit{Source Level} (SL) attenuated by the \textit{Propagation Loss} (PL) remains above the receiver \textit{Detection Threshold} (DT).
This space depends in part on the equipment used (microphone, recorder, windscreen, protection, ...), on the signal analysis methods (including the algorithms for acoustic sources detection and counting) but also on the environment of the recorder (position, topography, ground type, background noise), and atmospheric conditions (wind, temperature, humidity).
In mountainous environments, the influence of topography is particularly important, and the DS is expected to be not  omnidirectional and to vary from one location to another. 
In addition, the DS can vary over time due to change in meteorological conditions and snow cover.

In a previous study~\citep{guibard_influence_2022}, we used an acoustic propagation model based on the Wide Angle Parabolic Equation (WAPE) method to investigate sound propagation from a source to a receiver and estimate the \textit{Active Space} of Rock Ptarmigans (\textit{Lagopus Muta}), that is the space in which a singing bird can be detected by receivers.
In this article, we emphasize that by applying the principle of reciprocity to a sound propagation model, the DS of a recorder can be estimated in a mountainous environment, taking into account environmental parameters.
To illustrate the method, we take as an application case the monitoring of Rock Ptarmigans in the French Alps during a snowy period. 
This choice is motivated by long-term survey of this species on this site~\citep{marin_cudraz_acoustic_2019,novoa_demographic_2019}, by the availability of environmental data (wind, temperature, terrain elevation, acoustic impedance of snow) and a good knowledge of sound propagation following field measurements and a previous study of Rock Ptarmigan active space.

Through this application case we outline the efficiency of the method to estimate DS and illustrate its
potential for ecoacoustic studies and PAM campaigns. 
For networks of ARUs, DS estimates can help optimize the number and placement of recorders. 
They can also be used to quantify the overlap between the DS of neighboring recorders and assess the probabiliy that several units detect the same source. 
In addition, characterizing how DS varies across recording sites and over time can help account for differences in detectability when computing quantitative indicators and could be used to correct the estimates derived from the recordings.

This article is structured as follows. 
We first describe in Sec.~\ref{sec:methode} the method based on reciprocity to compute PL and present in Sec.~\ref{sec:PL:validation} its validation by comparing the results obtained with this approach to those obtained from a direct simulation from a source to a receiver.
We then detail in Sec.~\ref{sec:application} through a concrete case how to assess the extent of the DS based on PL maps and other environmental parameters, including background noise.
In Sec.~\ref{sec:discussion}, we discuss the results concerning the variability of the DS, in relation to the vocal activity measured on-site.
Finally, concluding remarks are given in Sec.~\ref{sec:conclusion}.

\section{Method}\label{sec:methode}
 
The ability of a receiver to detect a sound source is such that the \textit{Source Level} (SL) attenuated by the \textit{Propagation Loss} (PL) is above the \textit{Detection Threshold} (DT) of the receiver, which depends on the \textit{Background Noise} (BN) level and the minimal \textit{threshold Signal to Noise Ratio} ($\rm SNR_{th}$) that allows detection. 
These parameters being evaluated in dB, it is then assumed that a source is detected if 
\begin{equation}
	\label{eq:DS:limit}
    \rm SL+PL \geq DT \ with \  DT = BN + SNR_{th}
\end{equation} 
If this condition is fulfilled, the source is within the detection space, otherwise it is outside, which leads to binary detection maps. 

In the present study, the sound source is the Rock Ptarmigan, which level is set according to field observations.
As detailed in Section~\ref{sec:application}, the detection threshold is determined from the performance of the algorithm used for source detection and the background noise levels from on site audio recordings.
To estimate the PL, an efficient numerical method is proposed and detailed in this section. 
It is validated in Section \ref{sec:PL:validation}, and applied in Section \ref{sec:application} where the method to estimate the other parameters is detailed. 

\subsection{Alpine environment}

\begin{figure*}
\centering
\includegraphics[width=\textwidth]{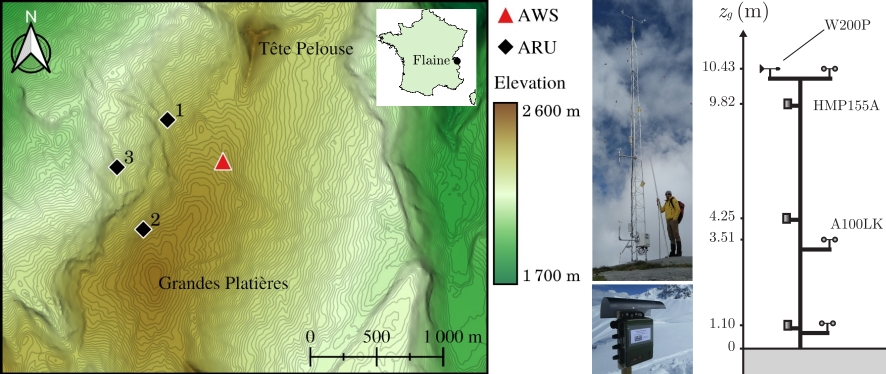}
\caption{DEM of the Flaine site with AWS and ARUs locations (contour lines every 5 m). Picture of the AWS Flaine in July 2021 (man for scale). Picture of the ARU~1 on site. Sketch of the AWS with detailed sensor types and fixed heights: $z_{\rm g}$ is relative to the snowpack surface, regardless of the snow depth.}
\label{fig:flaine_site}
\end{figure*}
To demonstrate the application of the method we consider a location in the french Alps (45.99~N, 6.73~E, 1900 to 2480~m a.s.l., Flaine, Savoie, France) which is a ski resort where a population of rock ptarmigans are studied for years \citep{novoa_demographic_2019,marin_cudraz_acoustic_2019}. 
It is a typical montaneous  environment upon the tree line. 
In spring a thick snowpack still covers most of the domain. 
The digital elevation model (DEM) of the bare ground with 5~m resolution provided by the french National Geographic Institute (IGN\@: institut national de l’information géographique et forestière) is plotted in Fig.~\ref{fig:flaine_site}. 
To avoid steep edges and to mimic the natural filling of depressions by snow, a smoothing (low-pass) filter has been applied to the DEM\@. 
Acoustic properties of the snow are taken from a previous study on the same site \citep{guibard_influence_2022}.

\subsection{Meteorological conditions and sound speed determination}

To collect data on local atmospheric conditions, a stand-alone automated weather station (AWS) was installed in the center of the site, in an open area and far from the cliffs (see Fig.~\ref{fig:flaine_site}). 
The AWS was composed of a wind vane (W200P, Vector Instruments, Saint Asaph, UK), three anemometers (A100LK, Vector Instruments) and three temperature and humidity sensors (HMP155A, Vasaila, Vantaa, Finland) vertically arranged as detailed in a diagram Fig.~\ref{fig:flaine_site}. 
An atmospheric pressure sensor (PTB110, Vaisala) was installed in the acquisition box. 
All sensors were connected to a data acquisition system (CR1000X, Campbell Scientific, Montrouge, France), which recorded all integrated quantities over 1 minute periods, with reference to the coordinated universal time (UTC). 
Recorded data are wind direction WD, wind speed $U$, temperature $T$, relative humidity RH, and pressure $P_0$. 
These data were extrapolated by a fitting procedure to obtain local wind and temperature profiles in accordance with the Monin-Obukhov similarity theory \citep{monin_atmosphere_1954} using the Businger-Dyer relations~\cite{salomons_computational_2001}. 
These profiles depend on meteorological parameters: $L_{\rm MO}$ the Monin-Obukhov length,  $\theta_*$ the temperature scale, $u_*~{\rm}$ the friction velocity, $Q_{\rm H}$ the sensible heat flux at ground level, and $T_0=T(z_{\rm g}=0)$ the air temperature at ground level, with $z_{\rm g}$ the vertical height relative to the ground~\citep{ostashev_acoustics_2016}. The roughness length is set to 0.1.
From these profiles, we determine the local sound speed profile:
\begin{equation}
	c_0(z_{\rm g}) = \sqrt{\gamma r T(z_{\rm g})},
	\label{eq:cz_recip}
\end{equation}
%
with $\gamma=1.4$ the ratio of the specific heats and $r = \mathrm{287~J.kg^{-1}.K^{-1}}$ the specific gas constant. 

We also define the  effective sound speed profile $c_{\rm eff}$ used in the numerical simulations as the sum of the  sound speed and the horizontal component of the mean wind speed projected in the direction of propagation as:
%
\begin{equation}
	c_{\rm eff}(z_{\rm g}) = c_0(z_{\rm g}) + U(z_{\rm g}) \cos \psi,
	\label{eq:ceff} 
\end{equation}
with $\psi$ the angle between the wind direction and the transect direction from the source.

\subsection{Acoustic source} \label{sec:source}
\begin{figure}
     \centering
     \includegraphics[width=0.98\textwidth]{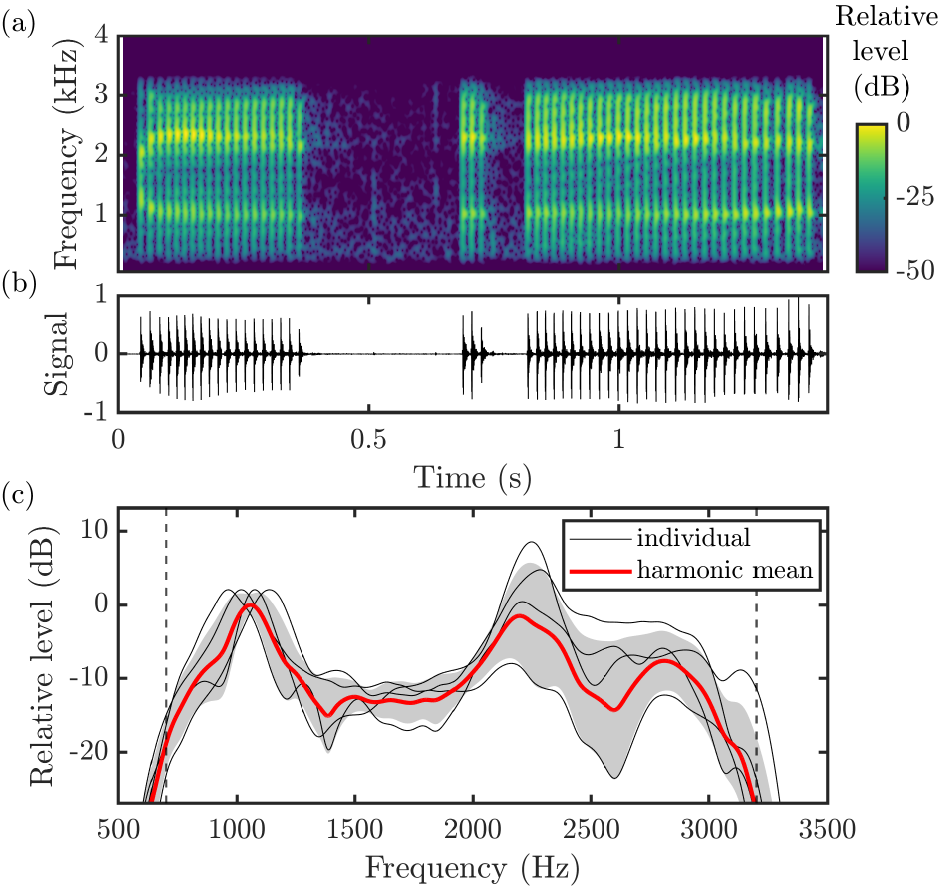}
     \caption{Example of (a) spectrogram (relative pressure level) and (b) waveform (pressure normalized by the maximum amplitude) of a male Rock Ptarmigan call. (c) Spectra normalized according to the first formant (black) for four recordings and (red) harmonic mean. The shaded area indicates the standard deviation.}
     \label{fig:spectro_lago}
\end{figure}
The acoustic source considered in this study is the call of the rock ptarmigan.
These birds typically vocalize during a \textit{display flight}, which allows them to be heard beyond their own territory by potential mates or rivals. 
Based on field observations, we will assume that the acoustic source is located at an height of 15 meters above the ground.
As shown in Fig. \ref{fig:spectro_lago}, the ptarmigan’s call consists of a train of pulses filtered around formants located, notably, near the frequencies of 1100 and 2200 Hz. 
These frequencies may vary slightly from one individual to another and are generally subject to slight modulation during the call.
As the sound propagation numerical model solve the equations in the frequency domain, in the following we will consider either the mean spectrum given in Fig. \ref{fig:spectro_lago} deduced from on-site recordings, or for sake of simplification only the two main frequencies 1100 Hz and 2200 Hz with equal amplitude.

The \textit{source level} (SL) is an important parameter, but it is difficult to evaluate.
On the basis of on-site observations and measurements with a sound level meter for four male individuals, and accounting for the spatial decay in free field from the recorded level, we obtained an estimate of the mean source level: $\rm SL = 85 \pm 2$ dBSPL. 
This value is considered as a fixed valued in the following.
It should be interpreted with caution, as these results are derived from a limited number of measurements with no control for directivity and imprecise estimate of distance. However, the order of magnitude is consistent with on-site observations.

\subsection{PL computation using WAPE method and reciprocity} \label{sec:PL-computation}

\begin{figure}
\centering 
\includegraphics[width=\columnwidth]{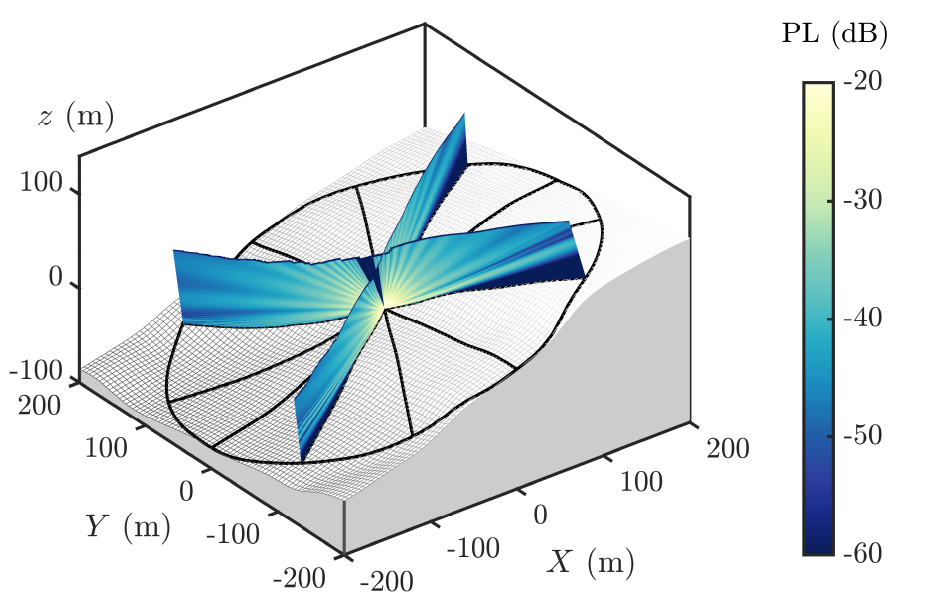}
        \caption{
            Illustration of the N$\times$2D approach: The propagation loss is computed in vertical planes for several azimuthal angles around the source to obtain  a 3D field.}
 \label{fig:coordinates}   
\end{figure}
We compute the PL by performing numerical simulations based on the wide angle parabolic equation. 
WAPE is derived from an one-way approximation of the Helmholtz equation and is an efficient computational method for long range sound propagation \citep{salomons_computational_2001}.
As described in \citep{guibard_influence_2022}, the WAPE is solved in two dimensions (2D) within vertical planes $(r,z)$ extending from the source at different azimuths with an angular step $\Delta\theta=2^{\circ}$ (see Fig.~\ref{fig:coordinates}). 
The solutions from these $N=2\pi/\Delta\theta$ slices are then combined to reconstruct the three-dimensional (3D) sound field.
For each 2D slice, the ground elevation is interpolated from the DEM at range intervals of $\Delta r = 5\,\mathrm{m}$. 
At each range step, the computational domain is rotated to align its lower boundary with the local ground segment (Figs. \ref{fig:recip_dom_2D_p1_angle_180}.a and \ref{fig:recip_dom_2D_p1_angle_0}.a).
This method provides acoustic pressure decay of an omnidirectional point source above a 3D topography and for an effective sound speed profile $c_{\rm eff}(z_{\rm g})$ as detailed in \citep{guibard_influence_2022}. 
The computation also considers atmospheric absorption, calculated from atmospheric pressure, relative humidity, and temperature according to the international standard \citep{iso_absorption_1993}. 

\begin{figure}
\centering 
\includegraphics[width=0.95\textwidth,trim={0 0.78cm 8cm 0},clip]{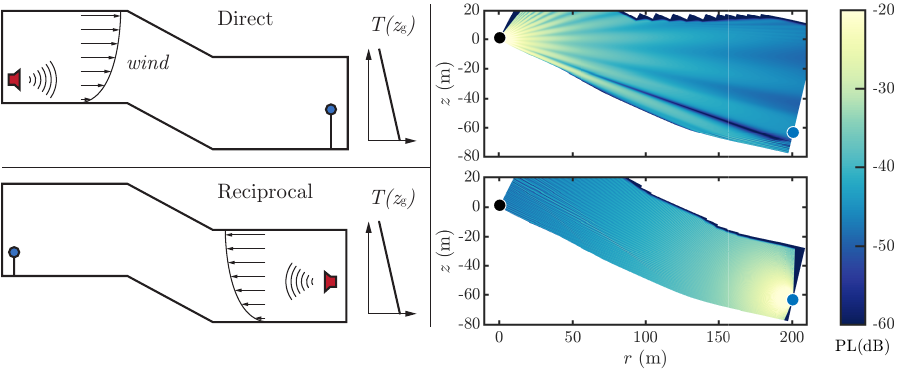}
\caption{Sketch of the direct and reciprocal configurations. In the direct configuration, the temperature and wind profiles are prescribed. In the reciprocal configuration, the source and receiver are interchanged and both the propagation direction and the wind profile are reversed. }
\label{fig:recip_principe}
\end{figure}

To estimate the DS of a receiver (a recorder, a human listener, or an animal listener), one approach is to simulate sound propagation from each possible source location to the receiver (\textit{direct computation}). This determines whether the received signal level remains above the receiver’s detection threshold after accounting for propagation loss. When generating DS maps, this approach is computationally expensive because it requires a separate simulation for each grid point treated as a possible source location.
Thus we propose to use the \textit{reciprocity principle} and invert the source and the receiver role to estimate the PL  \citep{helmholtz_theorie_1860}. 
Indeed, PL computation by considering a source at the receiver position is more efficient and permits to obtain the DS from a single simulation.
Note that in the case of a moving atmosphere as considered in the following, reciprocal calculation needs to fulfill the \textit{Flow Reversal Theorem} (FRT)  \citep{howe_aerodynamic_1975}. 
The FRT states that the reciprocity principle remains valid for a moving medium, provided that the direction of convection is reversed, as shown in Fig.~\ref{fig:recip_principe}.
In the following we adapt a code previously developed for AS estimation based on the WAPE \citep{guibard_influence_2022} to reciprocal computations, but the same approach could be used with a different propagation model.

Considering the application case, all results shown in this article (DS and PL) have been obtained for acoustic sources heights of 15~m (corresponding to the flight height of birds), and receiver height of 1.5~m (corresponding to ARU height).
Following results are given either at a single frequency (1000 Hz), or at the two main frequencies of the Ptarmigan call (1100~Hz and 2200~Hz), or for a wider range corresponding to the its spectrum.
The computation costs for a DS evaluated at ARU~3 up to a distance of 1000~m with a single Xeon Gold 6226R core are respectively 3.6~h and 14.1~h for the 1100~Hz and 2200~Hz frequencies if the code is written in Matlab.

To apply the FRT in the reciprocal WAPE simulation, we replace the actual mean wind velocity profile
$U(z)$ with its reversed counterpart, $-U(z)$.
This leads to modify the associated profile defined in Eq.~(\ref{eq:ceff}) and define the reciprocal effective sound speed as 
\begin{equation}
	c_{\rm eff}(z_{\rm g}) = c_0(z) - U(z_{\rm g}) \cos \psi,
	\label{eq:ceff_recip}
\end{equation}
The temperature profile remains the same in both computations and so does $c_0(z)$.
Note that reversing both the propagation direction and the wind speed profile leads to the same $c_{\rm eff}$ profile used in the direct and reciprocal computations. That is why a unique $c_{\rm eff}$ profile is shown in the following figures.

\section{Validation} \label{sec:PL:validation}

In order to validate the reciprocal WAPE method we  compare direct and reciprocal computations using the recorder positions and other parameters from the measurement campaign detailed in Section~\ref{sec:methode}.
We first show and discuss results in $(r,z)$ vertical planes for propagation in illuminated and shadow zones. Then, we compare top view maps (i.e. in the plane $(X,Y)$) of 3D results obtained from $N$ vertical planes as explained in Section \ref{sec:PL-computation}.

\subsection{Line-of-sight propagation}

\begin{figure}
\centering \includegraphics[width=0.8\textwidth]{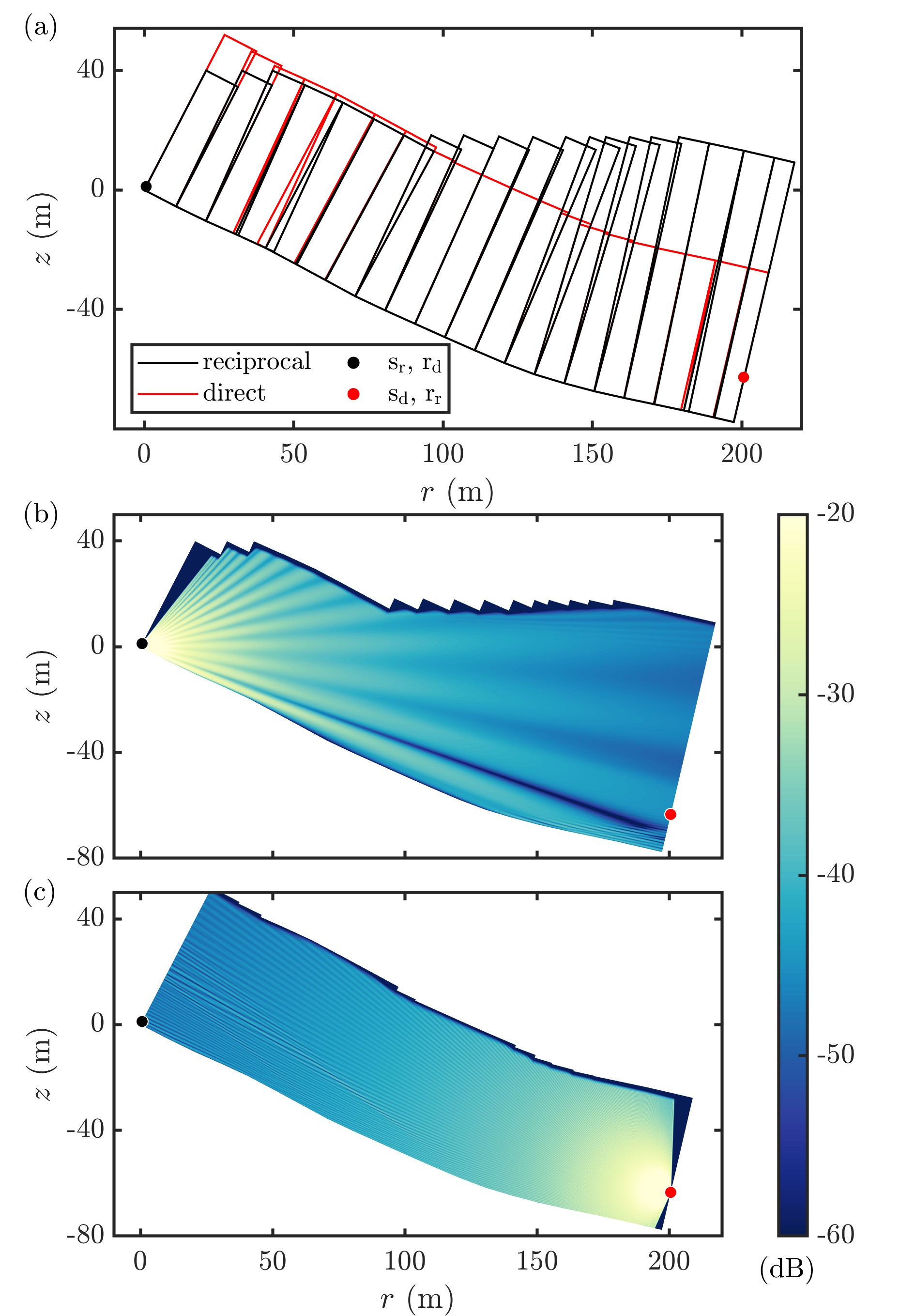}
\caption{Line-of-sight case: (a) Rectangular computational domains used for the reciprocal and direct simulations, corresponding to propagation towards the right and left, respectively, with the source and receiver positions interchanged. Maps of PL at 1000~Hz for  (b) reciprocal and (c) direct simulation. A homogeneous atmosphere at rest is considered.}
\label{fig:recip_dom_2D_p1_angle_180}
\end{figure}

Validation is first performed for line-of-sight propagation, meaning there is a straight path between the source and the receiver. A realistic terrain profile, extracted from the DEM of the Flaine site, is considered with source and receiver heights equal to $1.5~{\rm m}$ and $15~{\rm m}$, respectively. The source-receiver horizontal distance is set to 200~m. The computation domains used in the reciprocal and direct simulations are drawn in Fig.~\ref{fig:recip_dom_2D_p1_angle_180}~(a). The domains are defined in such a way that the terrain profiles match perfectly between the two simulations.

The WAPE simulations are first performed at 1000~Hz in a homogeneous atmosphere at rest. The resulting PL maps are shown in Fig.~\ref{fig:recip_dom_2D_p1_angle_180}~(b) and (c). The pressure fields obtained in the two simulations differ substantially throughout the computational domains, which is expected because the reciprocity principle guarantees identical results only at the interchanged source and receiver positions.

\begin{figure}
\centering
\includegraphics[width=0.98\textwidth]{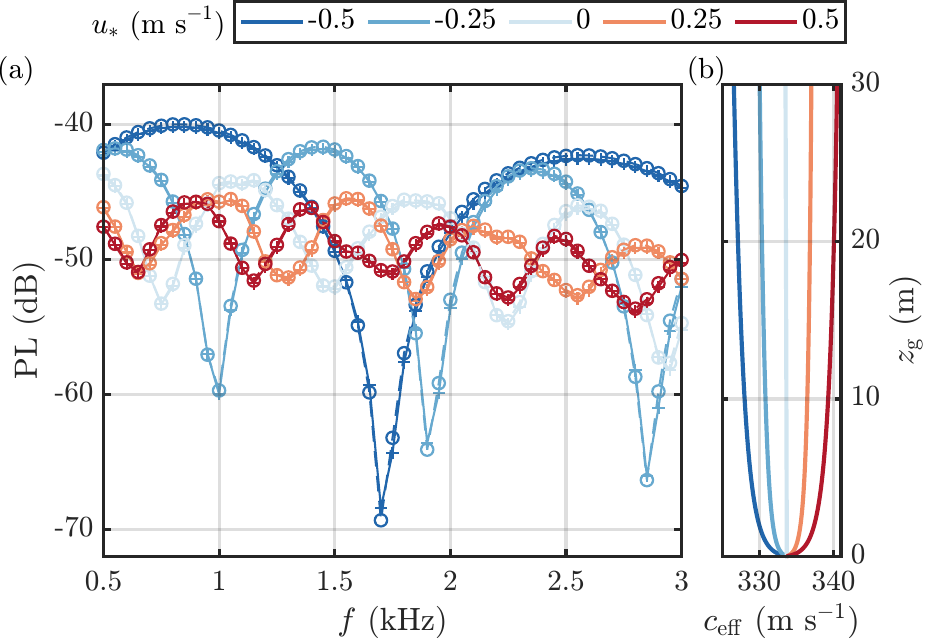}
\caption{(a) PL spectrum in several wind conditions for reciprocal (solid line, $+$) and direct (dashed line, $\circ$) simulations and  (b) corresponding effective sound speed profiles associated for the line-of-sight case.}
\label{fig:recip_spectres_2D_p1_angle_180}
\end{figure}

The same simulation is reproduced on the frequency band [500--3000]~Hz with a 50~Hz step, and for five  refraction conditions, corresponding to $u_*$ varying from $-0.5$ to $0.5~{\rm m/s}$,   $\theta_*=0$, and $L_{\rm M0}=100$~m. Fig.~\ref{fig:recip_spectres_2D_p1_angle_180} compares the PL spectra at the receiver for the direct and reciprocal simulations. The levels perfectly match  on the whole frequency band. Differences of approximately 1~dB are observed near the dips for $u_*=-0.5~\mathrm{m\,s^{-1}}$ and $u_*=-0.25~\mathrm{m\,s^{-1}}$. Because the interference pattern is highly sensitive to the geometry, these small discrepancies are attributed to slight differences in the numerical representation of the source and receiver positions and of the underlying topography in the direct and reciprocal configurations.

To quantify the difference between the reciprocal and direct simulations over the entire frequency band using a single metric, we introduce the global propagation loss, $\mathrm{PL}_g$, defined as
\begin{equation}
    \mathrm{PL}_g = 10\log_{10}\left[\int_{f_1}^{f_2}10^{[\mathrm{SL}(f)+\mathrm{PL}(f)]/10}
        \,\mathrm{d}f\right] - \mathrm{SL}_g ,
\end{equation}
where $f_1$ and $f_2$ denote the lower and upper bounds of the frequency band, respectively, and $\mathrm{SL}_g$ is the global source level integrated over the same frequency band. 
This definition therefore weights the propagation loss by the spectrum of the Rock Ptarmigan's call shown in Fig.~\ref{fig:spectro_lago}~(c). 
The global propagation losses obtained from the reciprocal and direct simulations are then compared through:
\begin{equation}
    \Delta\mathrm{PL} =  \mathrm{PL}_g(\mathcal{R}) - \mathrm{PL}_g(\mathcal{D}),
\end{equation}
where $\mathcal{R}$ denotes the reciprocal simulation initiated from the receiver, and $\mathcal{D}$ denotes the direct simulation initiated from source point.
For all five atmospheric conditions considered, $\Delta\mathrm{PL}$ remains between $-0.2$ and $0~\mathrm{dB}$. 
This close agreement demonstrates that the reciprocal computation accurately reproduces the overall levels for line-of-sight propagation.
\begin{figure}
\centering \includegraphics[width=0.7\textwidth]{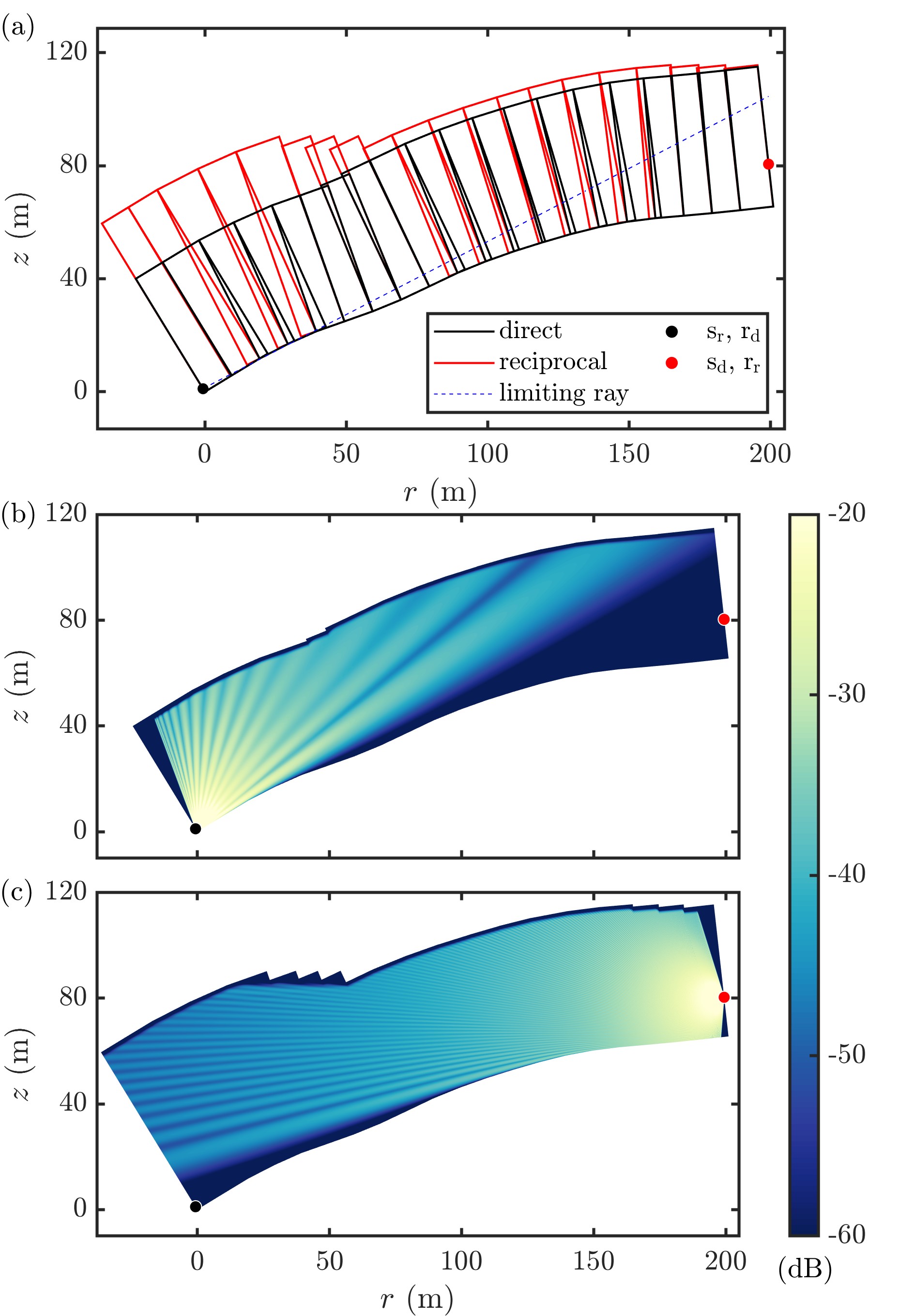}
\caption{Shadow zone case: (a)~Rectangular computational domains used for the reciprocal and direct simulations, corresponding to propagation towards the right and left, respectively, with the source and receiver positions interchanged. The dashed line is the limiting ray that separates the line-of-sight region and the shadow zone. 
Maps of PL at 1000~Hz for (b) reciprocal and (c) direct simulations. A homogeneous atmosphere at rest is considered.
}
\label{fig:recip_dom_2D_p1_angle_0}
\end{figure}

\subsection{Propagation in a shadow zone}

We now consider a different terrain profile to investigate a configuration in which the receiver is not in the direct line of sight of the source. As illustrated in Fig.~\ref{fig:recip_dom_2D_p1_angle_0}~(a), the source--receiver path is obstructed by the terrain and the receiver is located within the geometrical shadow zone.

As for the previous case, the PL maps in Fig.~\ref{fig:recip_dom_2D_p1_angle_0}~(b) and (c) show the solution obtained for the reciprocal and direct simulations for a homogeneous atmosphere at rest at 1000~Hz. It is clear that for both simulations the receiver is in the shadow zone.
\begin{figure}
    \centering \includegraphics[width=0.98\textwidth]{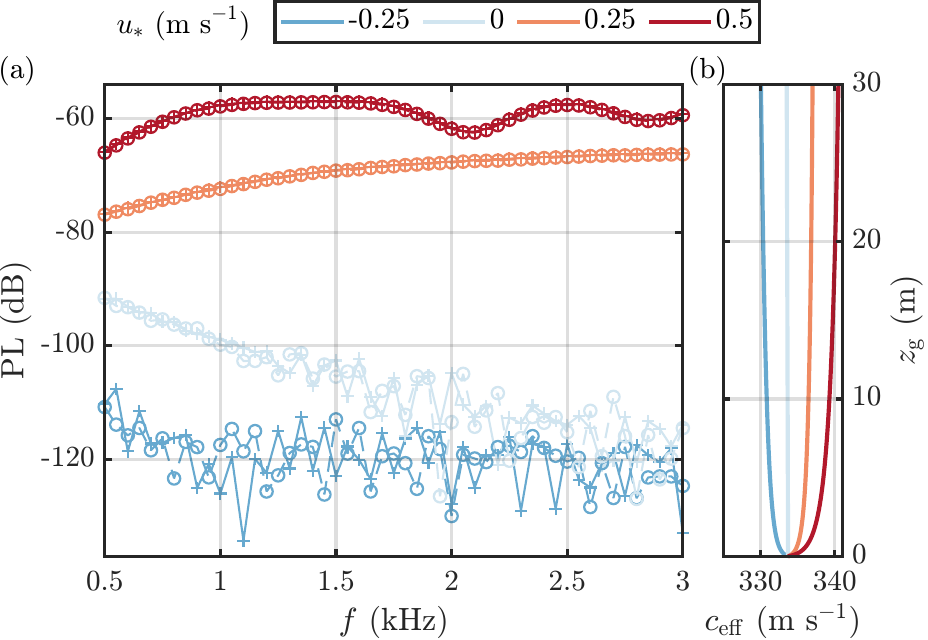}
    \caption{(a) PL spectrum in several wind conditions for reciprocal (solid line, $+$) and direct (dashed line, $\circ$) simulations and  (b) corresponding effective sound speed profiles associated  for the shadow zone case.}
    \label{fig:recip_spectres_2D_p1_angle_0}
\end{figure}
\begin{figure*}
    \centering
    \includegraphics[width=\textwidth]{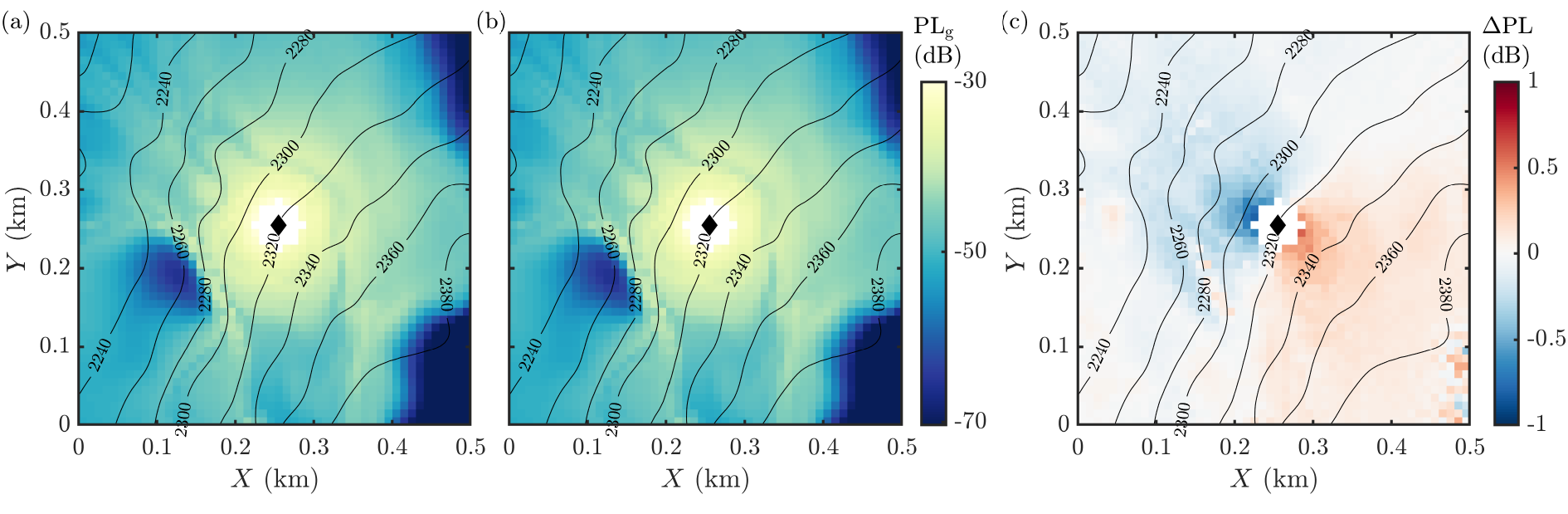}
    \caption{$\mathrm{PL}_g$ for (a) direct  and (b) reciprocal simulations for ARU~1, and (c) corresponding $\Delta {\rm PL}$. The ARU location is indicated by a diamond.}
    \label{fig:PL_AB_b1}
\end{figure*}

The results of the broadband simulations are presented in Fig.~\ref{fig:recip_spectres_2D_p1_angle_0}. 
For $u_*=0$ and $-0.25~\mathrm{m\,s^{-1}}$, the receiver lies within the shadow zone, resulting in very low levels, with PL values below $-90$ and $-110~\mathrm{dB}$, respectively. 
At such low levels, the PL spectra are affected by spurious numerical noise, leading to discrepancies between the direct and reciprocal simulations. 
Nevertheless, the difference in global propagation loss, $\lvert\Delta\mathrm{PL}\rvert$, remains below $2~\mathrm{dB}$. 
For $u_*=0.25$ and $0.5~\mathrm{m\,s^{-1}}$, atmospheric refraction redirects acoustic energy towards the  receiver, resulting in higher PL values. 
Consequently, with $\lvert\Delta\mathrm{PL}\rvert$ less than $0.2~\mathrm{dB}$, the PL spectra obtained from the direct and reciprocal simulations again show excellent agreement. 

Overall, the agreement between the direct and reciprocal computations is highly satisfactory at long range, for both line-of-sight and shadow-zone configurations. 
Some discrepancies may arise in the spectra when only a very small amount of acoustic energy reaches the receiver. 
However, the corresponding sound pressure levels are too low for these discrepancies to be relevant in practice. 
Indeed, regions receiving such low acoustic energy lie outside the detection space.

\subsection{3D topography} \label{sec:recip3D_article3}

In this second validation step, we demonstrate the equivalence of the PL calculated using direct and reciprocal simulations for a realistic three-dimensional topography.
We consider the ARU~1 at the Flaine site, whose location is shown in Fig.~\ref{fig:flaine_site}. 
The wind is coming from east with  $u_*=0.15~{\rm m.s^{-1}}$, $\theta_*=0.05~{\rm K}$, and $L_{\rm M0}=25$~m. 
The simulations involve 2601 grid points for the source position, distributed at a spacing of $10~\mathrm{m}$ over a $500~\mathrm{m}\times500~\mathrm{m}$ area. 
In the direct configuration, 2601 simulations are run by positioning the source on a grid point and the receiver at the ARU location.
Conversely, in the reciprocal configuration, a single simulation is performed with the source located at the ARU position and receivers placed at the 2601 grid points. 
The sources or receivers at the grid points are located $15~\mathrm{m}$ above the local ground surface, whereas the reference source or receiver at the ARU position is located $1.5~\mathrm{m}$ above the ground.

The PL maps obtained from the direct and reciprocal simulations are shown in Figs.~\ref{fig:PL_AB_b1}~(a) and (b), respectively. 
The white disk of radius $50~\mathrm{m}$ centered on the ARU represents the near-field region, where the WAPE results are not considered. 
Indeed, because of its inherent paraxial approximation, WAPE is not valid close to the source. 
This region is included in the DS by default, under the assumption that any source located within $50~\mathrm{m}$ of the recorder would be detected. 
Indeed, assuming propagation primarily in a free field over a short distance, if SL = 85 dBSPL, then the detected level will be greater than 51 dBSPL if the source is at a distance of less than 50 meters.
The PL maps are not symmetrical with respect to the ARU, due to the surrounding topography.
Shadow zones are observed approximately $150~\mathrm{m}$ to the west and $250~\mathrm{m}$ to the east of the ARU. 
Overall, the PL maps obtained from the direct and reciprocal simulations are in close agreement. 
To quantify this, $\Delta\mathrm{PL}$ is shown in Fig.~\ref{fig:PL_AB_b1}~(c). 
The largest discrepancies, ranging between $-0.8$ and $0.6~\mathrm{dB}$, occur in the vicinity of the ARU and are likely related to the limitation of the WAPE method in the near field, as mentioned earlier.
Apart from these few points, $\Delta\mathrm{PL}$ remains between $-0.4$ and $0.4~\mathrm{dB}$, which demonstrates the validity of the reciprocity-based calculation in mountainous terrain.

Having demonstrated the validity of the proposed method for calculating the PL, we apply it in the following section to evaluate the detection space of three recorders, taking into account the measured background noise and meteorological conditions.

\section{Application} \label{sec:application}

In this section we discuss the variation of the detection space with the environmental parameters for the three ARUs on the Flaine site (Fig. \ref{fig:flaine_site}) in the context of a Rock Ptarmigan population survey campaign.
A first attempt to normalize vocal activity data by the detection space is discussed.

\subsection{From PL and audio data to DS }

Once the PL has been estimated from numerical simulations, it is necessary to define or estimate the other parameters in order to apply the condition given by Eq.~(\ref{eq:DS:limit}).
The source level (SL) was estimated as detailed in section \ref{sec:source}. 
The background noise (BN) level can be estimated from on-site audio recordings, and the minimum signal-to-noise ratio threshold ($\rm SNR_{th}$) depends on the performance of the detection algorithm, as detailed below.

\paragraph{Background noise level $L_{\rm eq}$}

Audio data were collected during a typical measurement campaign designed to survey Ptarmigan population.
Three ARUs (SM4 recorder, Wildlife Acoustics, Massachusetts, United States) were installed during the breeding season in spring 2021 to monitor vocal activity (VA) on site. 
They were fixed on stakes at 1.5~m above the snow and spaced at least 500~m apart as seen on the map plotted in Fig.~\ref{fig:flaine_site}, where the three ARUs are denoted by the index $i$, with $i=1,2$ or $3$.
Each ARU recorded eight 10-minute audio samples daily, from 70 minutes before dawn to 10 minutes after dawn, between May 21 and June 23, resulting in a total of 256 samples, denoted by the index $j$.
The ARUs have been previously calibrated in an anechoic chamber to evaluate their sensitivity.
The BN levels $L_{\rm eq}(i,j)$ were estimated for each ARU $i$ from each sample $j$ after band-pass filtering to fit the Rock Ptarmignan call frequency band.
It should be noted that weather and audio data were collected on site in 2021, when winter sports activities were stopped due to the pandemic of Covid 19. 
Thus, both anthropophony and disturbance of bird activity by humans were very limited compared to a typical spring season, and the background noise was mainly due to wind and rain.
To estimate the BN level $L_{\rm eq}$, signal segments containing ptarmigan calls, rain noise, or noise resulting from wind-induced excitation of the microphone were excluded.

\paragraph{Vocal activity} 

The \textit{Vocal Activity} VA$(i,j)$ is defined here as the percentage of time where a Ptarmigan call is detected in the recording number $j$ from the ARU $i$.
To estimate VA, audio analyses were performed with the Python code LagoNet~\citep{Rouch}.
For each stereo audio sample, only the least noisy channel (left or right) was considered.
The signal was filtered on the [400, 4000]~Hz frequency band corresponding to the ptarmigan spectrum. 
The Ptarmigans calls detection was performed using a convolutional neural network (CNN) algorithm, with an architecture inspired by previous work on automated identification of animal sounds \citep{ruff_cnn_2021}.
This CNN was trained to classify spectrogram samples with 40 mel frequency bands and 139 time steps  for each 10 minutes sample. 
It is composed of 4 convolution layers, 1 fully connected layer and 1 decision layer.
The algorithm estimates the probability of a ptarmigan call presence according to time windows of 0.66 second with a 33\% time overlap. 
The detection rates of LagoNet are: 97.4\% precision, 94.6\% recall, 94.3\% accuracy, and 96\% F1 score. 
The performance in terms of detection in noise was evaluated by adding random noise.
%
%
In the following results, to define the DS limits using Eq.~(\ref{eq:DS:limit}) the threshold that allows detection was set at ${\rm SNR_{th}=0.9~dB}$, value which ensures 95\% performance of the detection algorithm.

\paragraph{Detection Space and area $A_\perp$}

After completing PL computations for a given recorder $i$ and given atmospheric conditions corresponding to a given sample $j$, the DS is obtained by applying Eq.~(\ref{eq:DS:limit}) with the corresponding BN level $L_{\rm eq}(i,j)$ from audio recordings, and fixed values $\rm SL=85$ dB for the source level, and $\rm SNR_{th} = 0.9$ dB for the detection threshold above the BN level.
This leads to a 3D space, but since we consider birds that sing during display flights at around 15 meters above the ground, the information can be reduced and limited to the surface located 15 meters above the ground where sources can be detected.
To further simplify the analysis, we consider the top view of this surface, whose area $A_\perp(i,j)$ is considered hereafter as the parameter that characterizes the extent of the DS.
%
From the detection spaces of the three ARUs, the overlap is characterized in the same way as the area $A_\perp$ but considering only the surface where a source could be detected by at least two ARUs.

\subsection{Detection space and vocal activity variability} 
\label{sec:results_variability}

\begin{figure*}[!ht]
    \centering 
    \includegraphics[width=\textwidth]{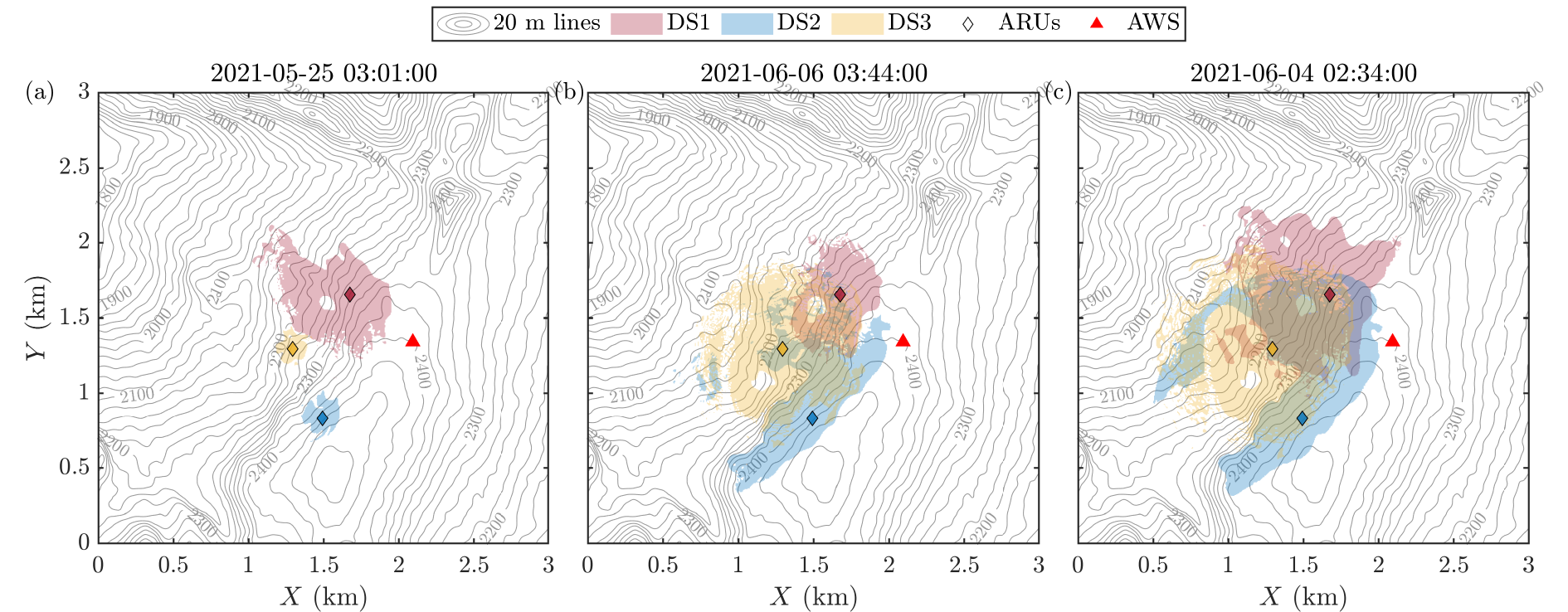}
    \caption{Detection spaces of the three ARUs on the Flaine site for three samples. BN levels L$_{\rm eq}$ at the ARUs~1, 2 and 3 are respectively (26.3, 41.1, 42.6~dBSPL), (30.8, 20.4, and 25.6~dBSPL), and (25.4, 15.8, and 24.6~dBSPL). Weather conditions are respectively: atmospheric pressure $P_0=[761;765;769]$~hPa, relative humidity RH$=[64;72;96]~\%$, mean temperature $T_0=[-7;2.4;5]^{\circ}$C, friction velocity $u_*=[0.46;0.17;0.11]~{\rm (m.s^{-1})}$, heat flux $Q_{\rm H}=[-128;-14;-6]~{\rm (W.m^{-2})}$, wind direction relative to north ($y$-axis) ${\rm WD=[-149;46;-139]~^\circ}$. 
    }
    \label{fig:maps}
\end{figure*}
In this section we discuss results obtained for the period from 24-05-2021 to 24-06-2021. 
The data from ARU 3 are undergoing more in-depth analysis, as vocal activity was primarily recorded by this device.

\paragraph{DS maps}
In order to outline the variability of the DS we plot in Fig. \ref{fig:maps} the top view of the maps obtained for three time samples with different meteorological conditions and background noise. 
First of all, it is clear that the DS of three ARUs  differ in both shape and area.
Contrary to what is usually assumed, for lack of a better characterization, none of the DSs exhibit circular symmetry. 
Indeed, the shapes strongly depend on the topography.
Secondly, it appears that the DS also varies significantly over time, in terms of both shape and surface area, which leads to substantial variations in the overlapping zones.
The meteorological conditions, the topography, and background noise interact to induce such variability in space and time.
By creating acoustical shadow zones, topography is mainly responsible for the shape of the DS. 
Variations of the meteorological conditions and background noise explain the modification of the shape with time.

For the present experiment, analysis of DS variations with the different meteorological parameters shows that wind influence on the day to day variability is far more significant than humidity and temperature. Thus we focus on this parameter in the following analysis.
Wind, as well as temperature gradients, modifies the PL, and can induce refraction that favors propagation in a specific direction, which explains why variations in the detection range are not omnidirectional.
From equation \ref{eq:DS:limit} the other main parameter that defines the DS limit is BN, which is characterized by the levels $L_{\rm eq}(i,j)$.

\begin{figure}
    \centering \includegraphics[width=0.8\textwidth]{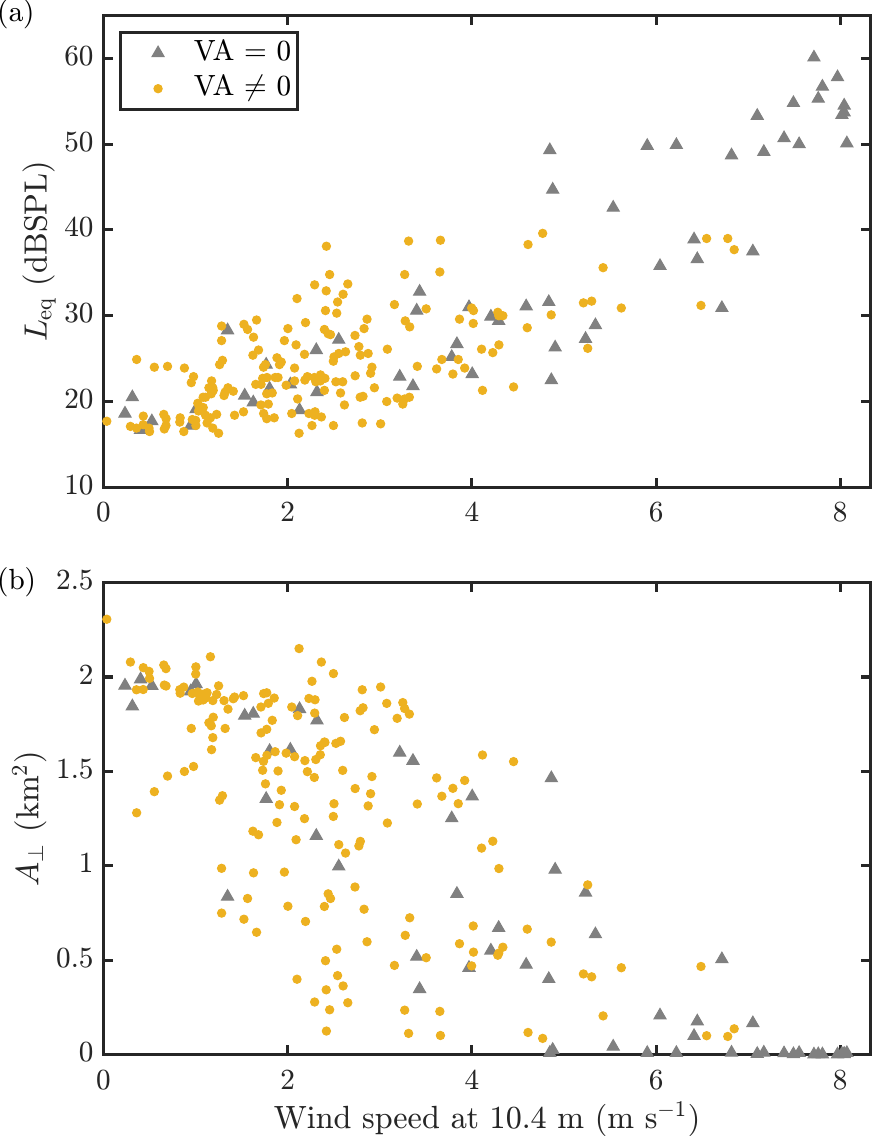}
    \caption{(a) BN level from ARU 3 and (b) DS area $A_\perp$ of ARU 3 as a function of the wind speed at a height of 10.4~m. Each point represents an audio sample $j$. Grey markers indicate samples in which no bird call was detected, either because no bird sang during the recording or because the BN level was too high.}
    \label{fig:dist_ARU3_Leq_flaine_11_def}
\end{figure}

Fig. \ref{fig:dist_ARU3_Leq_flaine_11_def} displays the variation of the BN levels and the DS area $A_\perp$ for ARU 3 with wind speed. While not fully correlated, wind speed and BN are linked, particularly during these quiet days with few human activity. As wind speed increases, the ambient noise level also tends to rise. The area $A_\perp$ 
follows an inverse trend and decreases as wind speed increases, while also exhibiting a wide dispersion of values.

\begin{figure}
    \centering \includegraphics[width=0.98\textwidth]{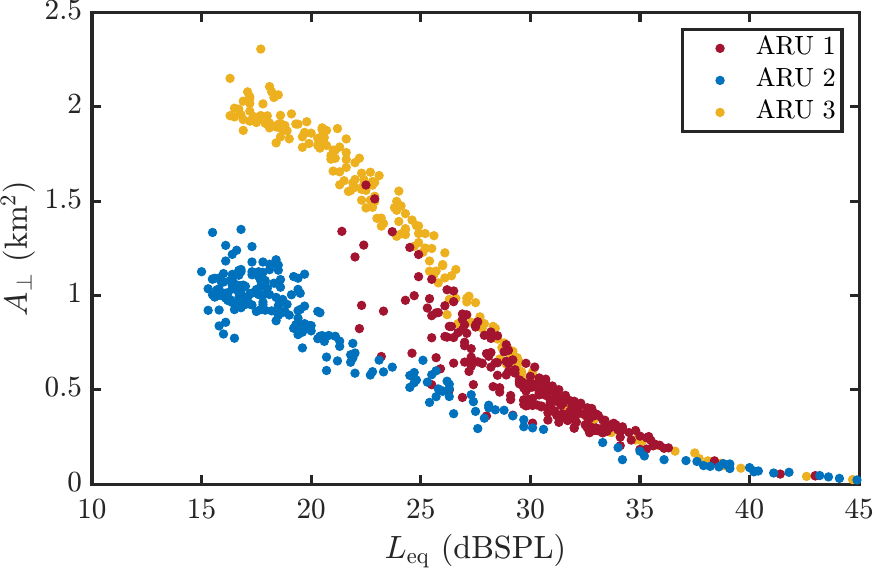}
    \caption{DS area $A_\perp$ as a function of the background noise for the 3 ARUs.}
    \label{fig:dist_ARU3_Leq_flaine_12_def}
\end{figure}

The wind affects both acoustic propagation, and thus the PL, and background noise. 
In other words, it influences two of the parameters in Eq.~(\ref{eq:DS:limit}).
In Fig. \ref{fig:dist_ARU3_Leq_flaine_12_def}, the DS area $A_\perp(i,j)$ of the three ARUs is plotted as a function of the BN level $L_{\rm eq}(i,j)$.
The fact that the data are less dispersed than those in Fig.~\ref{fig:dist_ARU3_Leq_flaine_11_def}~(b) suggests that the variation in DS is more strongly linked to the level of BN.
This can be explained in part by the fact that wind is not the only factor that generates background noise.
However, it should also be noted that wind measurements are taken at the weather station, which is indeed in the vicinity of the recording devices, but at a distance of several tens or hundreds of meters.
Consequently, the wind and audio measurements do not coincide exactly, neither in time nor in space.
As expected, for all ARUs, the observed trend is a decrease in $A_\perp$ as the BN increases.
A notable finding is that, while the area of ARU 2 can be as small as half that of ARU 3 at low BN levels (1 $\rm km^2$ versus 2 $\rm km^2$), at BN levels above 35 dB, all ARUs have the same area.
The interpretation of this result is that, at low BN levels, the topography surrounding each ARU is the main factor that determines the extent of the DS, whereas it exerts a much smaller influence when the BN level exceeds 35 dB.
Indeed, in cases with a high BN level, only sources located in the vicinity of an ARU can be detected, which explains why topography has less of an influence.

\begin{figure}
    \centering \includegraphics[width=0.98\textwidth]{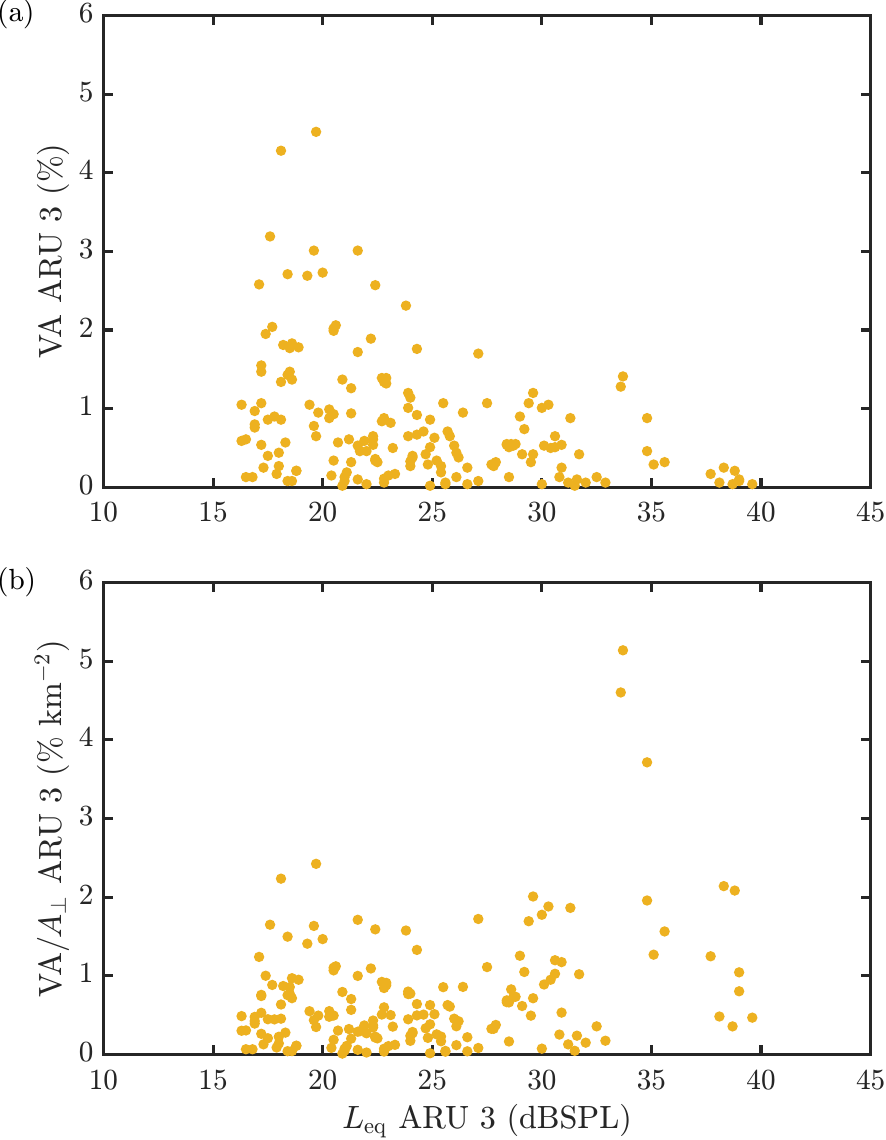}
    \caption{Vocal activity from ARU 3: (a) vocal activity VA in \% of time in audio recording and (b) vocal activity per area ${\rm VA}/A_\perp$ in $\rm \%~km^{-2}$. Each point represents an audio sample $j$.}
    \label{fig:dist_ARU3_Leq_flaine_13_def}
\end{figure}
Given that $A_\perp$ decreases significantly as BN increases, by a factor of up to 1/8 for ARU 3 if the BN level rises from 15 to 35 dB SPL, the amount of detected vocal activity should also be lower, assuming a homogeneous distribution of the birds.
As defined previously, the "raw" vocal activity index, $\rm VA$ expressed as a percentage, indicates the proportion of time during which a ptarmigan’s call is detected in the audio recordings.
The values of $\rm VA(3,j)$ for ARU 3 are plotted in Fig. \ref{fig:dist_ARU3_Leq_flaine_13_def} (a), in relation to the BN levels $L_{eq}(3,j)$.
As expected, there are more detections when BN is low since the detection space is larger, which allows for the detection of distant birds. 
To compensate for the effect of the DS variation on the amount of detected vocal activity, we can define a new index that characterizes the spatial density of vocal activity by dividing $\rm VA$ by the detection area: 
\begin{equation}
    {\rm VA \ spatial \ density = VA} / A_\perp \ .
\end{equation}
This vocal activity per area index ${\rm VA/}A_\perp$ in $\rm \% / km^2$ is calculated using the results of simulations plotted in Fig. \ref{fig:dist_ARU3_Leq_flaine_12_def}.
Results are plotted for ARU 3 in Fig. \ref{fig:dist_ARU3_Leq_flaine_13_def} (b).
As expected, the scattering of data is reduced by weighting each $\rm VA(3,j)$ index value by its detection area $\rm A_\perp(3,j)$ obtained by simulations fed by the corresponding atmospheric data and BN levels $L_{eq}(3,j)$ from audio recordings.
\begin{figure*}
    \centering \includegraphics[width=1\textwidth]{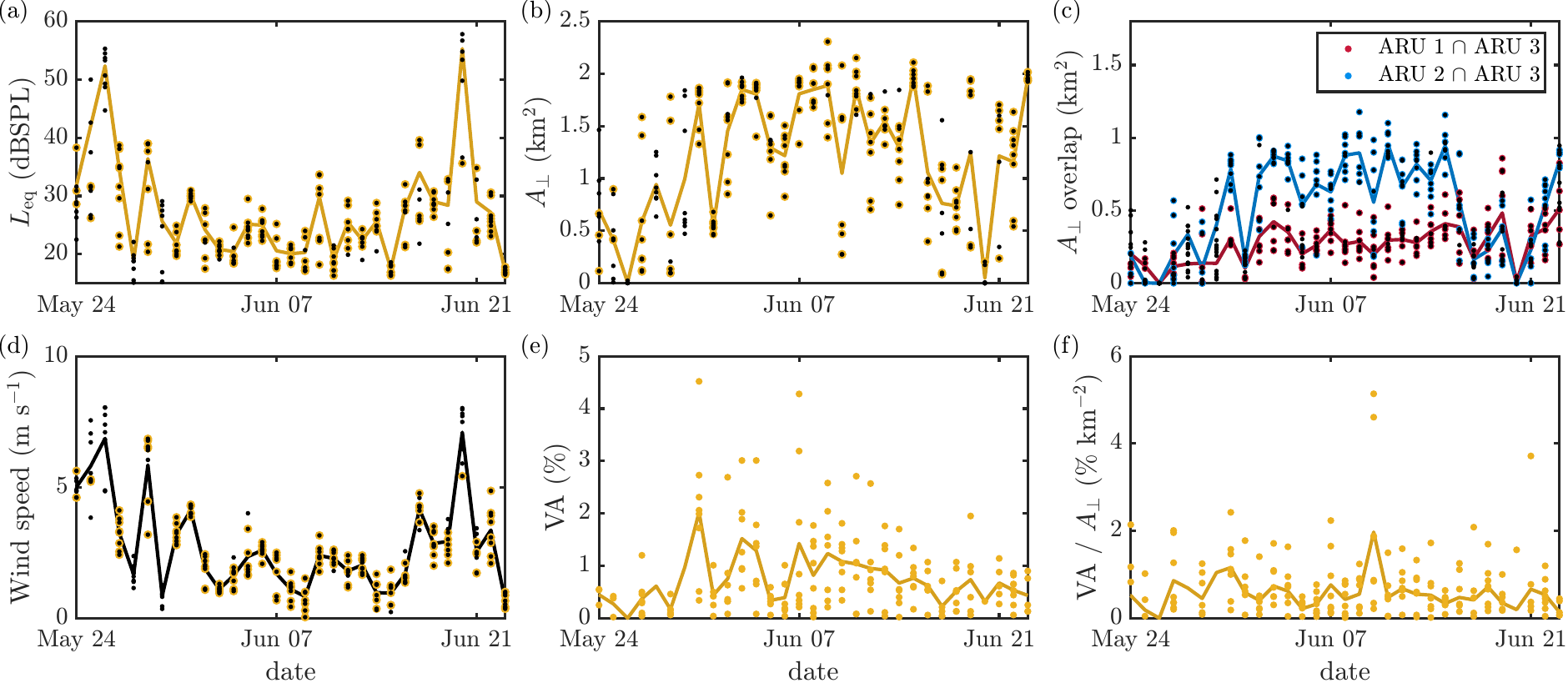}
    \caption{Daily data. Black dots indicate samples where no call has been detected and solid lines average daily values. (a) ARU~3 BN level $L_{\rm eq}(3,j)$; (b) Detection area of ARU~3 $ A_\perp(3,j)$; (c) Overlap of detection areas between ARU~3 and ARU~1, and between ARU~3 and ARU~2; (d)~Wind speed at 10,4 meters height; (e) Vocal activity ${\rm VA}(3,j)$ detected from ARU~3; (f) Vocal activity density ${\rm VA}(3,j)/A_{\perp}(3,j)$ deduced from (b) and (e).}
    \label{fig:dist_ARU3_flaine_time_62_article_def}
\end{figure*}

Regarding temporal variation, Fig. \ref{fig:dist_ARU3_flaine_time_62_article_def} presents the daily variation of the following parameters for the ARU~3: BN levels $L_{\rm eq}(3,j)$, detection area $A_\perp(3,j)$, overlap of the detection area between the ARU~3 and the ARU~1 or 2, wind speed at 10 meters, raw vocal activity ${\rm VA}(3,j)$, and spatial density of the vocal activity ${\rm VA}(3,j)/A_\perp(3,j)$ .
By comparing the variations in wind speed, $L_{\rm eq}$, and $A_{\perp}$, it can be observed, as expected, that when wind speed is higher, the BN is also higher, and the DS is reduced.
Consequently, the overlap between the DS of the ARUs is also greater when the BN is lower.
It is significant here between ARU 2 and ARU 3.
If we now examine the consequences for the detection of vocal activity, it appears that when the BN is lower, more calls are detected in the audio samples.

Thus, if we analyze the raw vocal activity data VA without taking into account the variation of the DS, we would conclude that there is less activity at the beginning and end of the observation period, therefore that there are potentially fewer birds on the site studied, or that they sing less.
But if we consider the variation of the DS, that is to say if the analysis is carried out on the basis of the index ${\rm VA}/A_\perp$, then it appears that the spatial density of $\rm VA$ is rather constant over the observation period.
It therefore appears that the variations in detected vocal activity are in fact mainly due to windier and therefore noisier conditions at the beginning and end of the observation period, which induces a reduced detection area $\rm A_\perp$.
Therefore, there is no evidence to suggest a variation in bird population or activity at the beginning or end of the observation period.
If we generalize this result, we can conclude that when performing a quantitative analysis based on the detection of particular sound events in audio recordings, it is preferable to define and ultimately analyze indices weighted by an indicator of the extent of the detection space of the device.

\section{Discussion} \label{sec:discussion}

The proposed method for evaluating DS and its application in the context of ecoacoustics highlights the variability of DS, both in shape and extent.
The DS varies first from location to another because topography creates shadow zones.
The DS then varies in time when atmospheric conditions change sound propagation, hence the PL. 
The wind is the primary influencing factor, but temperature gradients and humidity also modify the propagation and attenuation of sound.
Finally, the BN level defines the DS frontier. 
As shown in the previous section, the evaluation of the DS extent allows us to propose a normalized vocal activity indicator, $\mathrm{VA}/A_\perp$, which accounts for spatial and temporal variations in the DS.
This indicator, which characterizes the \textit{spatial density of vocal activity} around the ARU, should be more robust than an indicator based solely on vocal activity data without taking into account that the detection capability of the device may vary from measurement to measurement and from location to location.
This indicator is based on both sound propagation simulations and audio recordings made over several weeks, and it led to a different conclusion than that obtained by considering only the raw data of vocal activity without taking into account variations in the extent of the detection space.
While raw data suggest that vocal activity was weaker at the beginning and the end of the survey period, the indicator  ${\rm VA}/A_\perp$ is nearly constant. 
This suggests that observed variations in vocal activity, deduced from audio recordings, are likely to be primarily due to variations in the extent of the DS, related to higher wind and background noise at the beginning and the end of the survey period. 

Two limitations should nevertheless be kept in mind when interpreting $\rm VA$ and ${\rm VA}/A_\perp$. 
First, normalizing $\rm VA$ by the detection area accounts for variations in detectability, but not for differences in bird density or calling activity. 
Rigorously isolating the effect of DS extent on $\rm VA$ would therefore require independent estimates of bird density and calling activity, or at least explicit assumptions that bird density is spatially homogeneous and that calling activity is constant across the sites or periods compared. 
Without such information or assumptions, variations in VA cannot be unambiguously attributed to changes in detectability rather than to actual changes in bird abundance or vocal activity, and similar ${\rm VA}/A_\perp$ values may reflect contrasting ecological situations between sites. 
Second, where the detection spaces of neighboring ARUs overlap, the same individual may be detected by several units, potentially inflating vocal activity estimates. 
Quantifying this overlap is therefore a first step towards assessing and correcting such pseudo-replication. 
These limitations do not invalidate the proposed indicator, but they define its domain of validity and should be considered when comparing recording sites.

This study focused on the development of the method and drew upon a fairly comprehensive dataset, measured on-site.
This made it possible to feed the sound propagation model and the simulation code with consistent parameter values and input data.
However, it was applied to a limited number of recorders, only three, among which only one captured a significant amount of vocal activity.
The method should now be applied to a more extensive network of recorders, across different sites and for different species.
However, some difficulties may be encountered when analyzing passive acoustic monitoring recordings while accounting for DS variations. 
Specifically, detailed meteorological data are often not measured on-site synchronously with audio recordings, as installing a weather station is not always feasible. 
If synchronized meteorological data are not available it will not be possible to normalize indicators from audio data by its corresponding detection area as done in this study.
Nevertheless, it remains useful to first run simulations under the assumption of a quiet atmosphere to evaluate the influence of topography on the extent and shape of the DS, as well as the overlap between the DSs of neighboring ARUs, and then run a series of simulations under various typical atmospheric conditions for this environment to assess their impact on the DS.
This would make it possible to assess the uncertainty associated with variations in the DS and to take this into account when analyzing the audio data and evaluating ecological indicators.
If the wind speed is not measured, analyzing ambient noise in the recordings could be useful for detecting windy conditions that are most likely to alter the shape and reduce the extent of the DS.

In the context of ecoacoustics, DS estimation from sound propagation simulations could also be useful prior to a survey campaign when designing the network of ARUs. 
This could help optimize the positions of the ARUs, maximize the total DS, and assess the overlap of DS between the ARUs.
Since the DS and its variations depend on meteorological data and background noise, these parameters should be estimated from previous experiments on similar survey sites.
Performing numerical simulations using the minimum, maximum, and typical values of parameters would make it possible to quantify the uncertainty that might be expected when analyzing the data to be collected. 
This preliminary approach can also prove useful during the design phase of a monitoring campaign based on a network of ARUs.
 
\section{Conclusion} \label{sec:conclusion}

This article highlights that applying the principle of reciprocity to a sound propagation model is an effective method for calculating the detection space in scenarios where rugged terrain and changing atmospheric conditions must be taken into account.
The proposed method consists, as a first step, of calculating propagation loss maps using numerical simulations; subsequently, by taking into account source levels, background noise levels, and the detection threshold of the audio signal analysis method, it is possible to determine the boundaries of the detection space.
As indicated in the method description and the discussion, the model requires input parameters that are either measured on-site or estimated for similar experimental conditions.
When all environmental data and the soundscape can be measured on-site, it is possible to normalize the data derived from audio analyses to account for variations in the detection space. This was done here to determine a spatial density of vocal activity.

In most cases, atmospheric conditions are not recorded in the vicinity of the ARUs, and more often, they are not recorded at all during the measurement campaign.
Nevertheless, studying the variability in the extent of the detection space remains useful, as it constitutes a significant source of uncertainty.
Indeed, if the order of magnitude of the error resulting from variations in the extent of the detection space is known when analyzing quantitative indicators derived from audio signals, it may be possible to avoid certain erroneous interpretations, and perhaps to keep several hypotheses open, depending on the degree of uncertainty regarding the consistency of the data.
The ability to define indicators normalized by a parameter that characterizes the extent of the detection space should facilitate the comparison of results obtained at different times and using ARUs placed at various locations within an observation site.
Taking into account the detection space of each ARU should yield more consistent and robust data for comparing measurement campaigns conducted at different sites.

This study was made possible thanks to a fairly comprehensive dataset collected at the site (wind, temperature, pressure, acoustic impedance of the snow, and background noise).
Nevertheless, this approach could only be applied to a small number of recorders, only one of which detected a statistically significant quantity of vocalizations from the species under study.
The proposed method should therefore be applied to other PAM campaigns, and to expand and generalize this approach, and investigate which indicators can be corrected by considering the extent of the DS.

\section*{Acknowledgments}
The study was performed within the framework of the LABEX CeLyA (ANR-10-LABX-0060) of Université de Lyon, within the program "Investissements d’Avenir" (ANR-16-IDEX-0005) operated by the French National Research Agency (ANR). This work was granted access to the HPC resources of PMCS2I (Pôle de Modélisation et de Calcul en Sciences de l'Ingénieur de l'Information) of the École Centrale de Lyon, Écully, France.




\bibliography{biblio_refs}

\end{document}